\documentclass[utf8
               ]{jetp} 
\twocolumn

\renewcommand{\JETPlogo}{JETP}
\AtBeginDocument{\savebox{\rjournal}{\JETPlogo}}

\makeatletter
\def\end@dblfloat{%
  \if@twocolumn
    \@endfloatbox
    \ifnum\@floatpenalty <\z@
      \@largefloatcheck
      \global\dp\@currbox1sp %
      \@cons\@currlist\@currbox
      \ifnum\@floatpenalty <-\@Mii
        \penalty -\@Miv
        \@tempdima\prevdepth
        \vbox{}%
        \prevdepth\@tempdima
        \penalty\@floatpenalty
      \else
        \vadjust{\penalty -\@Miv \vbox{}\penalty\@floatpenalty}\@Esphack
      \fi
    \fi
  \else
    \end@float
  \fi
}
\makeatother

\begin{document}\English

\title{Testing a Model of the Extragalactic Background Light with 18 Years of Fermi-LAT Data}

\rtitle{Testing a Model of the Extragalactic Background Light\dots}

\author{A.~S.}{Kovankin}\email{kovankin.as23@physics.msu.ru}
\affiliation{Institute for Nuclear Research of the Russian Academy of Sciences\\
Moscow, 117312 Russia}
\affiliation{Sternberg Astronomical Institute,
Lomonosov Moscow State University\\
Moscow, 119234 Russia}
\affiliation{Faculty of Physics, Lomonosov Moscow State University\\
Moscow, 119991 Russia}

\author{M.~S.}{Pshirkov}
\affiliation{Institute for Nuclear Research of the Russian Academy of Sciences\\
Moscow, 117312 Russia}
\affiliation{Sternberg Astronomical Institute,
Lomonosov Moscow State University\\
Moscow, 119234 Russia}

\rauthor{A.~S.~Kovankin, M.~S.~Pshirkov}

\abstract{Gamma rays from distant blazars at energies above 100~GeV are attenuated by electron--positron pair production on photons of the extragalactic background light (EBL). We use 18 years of Fermi-LAT data to test the EBL model of Franceschini and Rodighiero. We analyze the brightest BL Lac objects, assuming that, on average, they have the same intrinsic spectral shape in the source rest frame. When attenuation is neglected, the spectra of distant BL Lac objects (at redshifts 0.6 and 0.43) are softer than those of nearby objects ($z<0.1$), with Kolmogorov--Smirnov $p$-values of $2.3\times10^{-3}$ and $9.0\times10^{-5}$, respectively. Once model attenuation is included, the spectra are consistent ($p=0.50$ and 0.78). Using 1677 photons from 73 BL Lac objects spanning redshifts from 0.03 to 1.1, we measure a scale factor of $b=0.87\pm0.13$ for the model optical depth. The data agree with the model and show no evidence of anomalous transparency of the Universe. For 23 BL Lac objects, we either revise the catalog redshift or identify it as unreliable.}

\maketitle


\section{Introduction}

The extragalactic background light (EBL) comprises radiation at wavelengths of 0.1--1000~$\mu$m accumulated over the history of the Universe. Its main components are direct starlight and light absorbed by dust and re-emitted in the infrared~\cite{dwek13}. The spectrum and evolution of the EBL trace the history of star formation, but bright foreground emission, particularly zodiacal light, complicates direct measurements~\cite{hauser01}. In the optical band, New Horizons partly overcame this difficulty. Observations made tens of astronomical units from the Sun showed that the background brightness is consistent with the integrated light from galaxies~\cite{postman24}.

Gamma-ray attenuation provides an alternative means of studying the EBL. High-energy gamma rays interact with background photons to produce electron--positron pairs~\cite{nikishov62,gould66}, reducing the flux from a distant source by a factor of $e^{\tau}$. The optical depth $\tau(E,z)$ increases with photon energy $E$ and source redshift $z$. This effect was detected in blazar spectra with Fermi-LAT~\cite{ackermann12} and H.E.S.S.~\cite{abramowski13} and subsequently quantified in several studies~\cite{abdollahi18,acciari19,greaux24}. An analysis of 15 years of Fermi-LAT data for more than 1500 blazars detected attenuation at $23\sigma$ and found its magnitude to agree well with current EBL models~\cite{banerjee26}.

Most such studies fit a smooth function to the intrinsic spectrum of each source. The spectral parameters are either determined at low energies, where attenuation is negligible, or fitted jointly with the optical depth. The result then depends strongly on the accuracy of the spectral extrapolation. An alternative is to relate the spectra of different sources statistically. For example, Sanchez et al.~\cite{sanchez13} assumed that the spectral breaks of 23 BL Lac objects between the Fermi-LAT band and the energies probed by ground-based Cherenkov telescopes were drawn from a common distribution. The increase in break amplitude with redshift was attributed to attenuation.

The question of the transparency of the Universe also motivates independent tests of EBL models. Two studies~\cite{horns12,rubtsov14} reported that, after correction for attenuation, the spectra of distant sources became anomalously hard at energies where the optical depth was appreciable. This could indicate that the Universe is more transparent to gamma rays than models predict. One proposed explanation is the conversion of photons into axionlike particles and back~\cite{troitsky17}. Other studies, however, found no such effect~\cite{biteau15,acciari19} or reported only low statistical significance~\cite{korochkin19}.

Fermi-LAT~\cite{atwood09} has surveyed the sky continuously since August 2008. Although its effective area above 100~GeV (about 1~m$^2$) is much smaller than that of ground-based instruments, the long exposure yields a homogeneous photon sample from many sources. Analyses of 16 years of data identified 107 clusters of photons above 100~GeV outside the Galactic plane~\cite{pshirkov26,kovankin25}. Most were associated with known BL Lac objects and confirmed in the 4FHL catalog~\cite{acero26}.

We use 18 years of Fermi-LAT data to test the EBL model of Franceschini and Rodighiero~\cite{franceschini17,franceschini18}, assuming that the intrinsic rest-frame spectra of BL Lac objects have the same shape on average. We first compare the spectra of BL Lac objects at $z_0=0.6$ and $z_0=0.43$ with those of nearby objects, for which attenuation is minimal. We then use the combined photon sample from 73 BL Lac objects at $0.03 < z < 1.1$ to measure a scale factor for the model optical depth.

\section{Data and Source Selection}\label{sec:data}

\subsection{Photons and clusters}

Following our earlier analyses~\cite{pshirkov26,kovankin25}, we selected SOURCE-class events above 100~GeV recorded at zenith angles below $105^\circ$. We extended those data sets with events recorded from August 9, 2024, through November 15, 2026. The full selection contains 54\,430 events from August 4, 2008, through November 15, 2026. Because of the bright Galactic diffuse emission, we excluded the latitude band $|b|<10^\circ$ and sources within it. The rest of the sky contributed 24\,729 photons.

We identified photon clusters with DBSCAN~\cite{tramacere13}, using the same parameters (a neighborhood radius of $0.3^\circ$ and a minimum of five photons) and significance criterion as in our earlier searches~\cite{pshirkov26,kovankin25}. The additional data increased the number of clusters from 107 to 116. Including 4FGL~J0039.1$-$2219 from our earlier source list~\cite{pshirkov26}, confirmed in the 4FHL catalog~\cite{acero26}, gives a final sample of 117 clusters containing 2221 photons.

We matched each cluster to a 4FGL source~\cite{abdollahi20}. Of the 117 sources, 112 appear in the 4LAC-DR3 catalog of active galactic nuclei~\cite{ajello22}. Because our method assumes a common average intrinsic spectral shape, we restricted the analysis to BL Lac objects. Other blazars typically have softer spectra above 100~GeV. The catalog lists redshifts for 87 of the BL Lac objects. Excluding one source at $|b|<10^\circ$ left 86. Clusters around the brightest blazars extend up to $0.7^\circ$. To limit background contamination, we selected photons within $0.3^\circ$ of each source, the DBSCAN neighborhood radius. At a mean density of 0.73 events per square degree, an aperture of this size contains an average of 0.2 background photons by chance.

\subsection{Redshifts}

\begin{table*}[t]
\tabl[1]{BL Lac objects with revised, disputed, or unreliable 4LAC-DR3 catalog redshifts ($z_{\rm cat}$). $N$ is the number of photons within $0.3^\circ$ of the source and $z$ is the adopted redshift. For excluded sources, a lower limit is given where available}
\vskip1.5mm
\hbox to\textwidth{\hss\footnotesize
\begin{tabular}{lcccl}
\hline
\rule{0pt}{2.5ex}Source & $N$ & $z_{\rm cat}$ & $z$ & Reference \\
\hline
\multicolumn{5}{c}{\rule{0pt}{2.5ex}Revised redshifts} \\
PG 1553+113 & 89 & 0.360 & 0.433 & \cite{johnson19,dorigo22} \\
PKS 0447$-$439 & 48 & 0.205 & 0.343 & \cite{muriel15} \\
3C 66A & 28 & 0.444 & 0.340 & \cite{torres18} \\
PKS 1440$-$389 & 28 & 0.065 & 0.1385 & \cite{goldoni21} \\
PMN J0209$-$5229 & 14 & 0.163 & 0.211 & \cite{goldoni21} \\
1RXS J144037.4$-$384658 & 8 & 0.350 & 0.358 & \cite{rajput25} \\
1RXS J194455.3$-$214318 & 7 & 0.410 & 0.426 & \cite{rajput25} \\
MG2 J190411+3627 & 6 & 0.078 & 0.090 & \cite{paiano20} \\
\hline
\multicolumn{5}{c}{\rule{0pt}{2.5ex}Disputed redshifts} \\
1ES 0502+675 & 42 & 0.416 & 0.340 & \cite{shaw13,goldoni21} \\
S5 0716+714 & 24 & 0.127 & 0.230 & \cite{dorigo22,pichel23} \\
S4 0954+65 & 6 & 0.367 & 0.367 & \cite{landoni15,becerra21} \\
KUV 00311$-$1938 & 5 & 0.610 & 0.610 & \cite{pita14,koljonen24} \\
GB6 J0316+0904 & 5 & 0.372 & 0.372 & \cite{chang19} \\
RX J0115.7+2519 & 5 & 0.358 & 0.358 & \cite{ahumada20} \\
\hline
\multicolumn{5}{c}{\rule{0pt}{2.5ex}Excluded sources} \\
1ES 0647+250 & 32 & 0.203 & $>0.29$ & \cite{paiano17} \\
RBS 970 & 15 & 0.124 & $>0.28$ & \cite{paiano17} \\
1H 1720+117 & 11 & 0.180 & $>0.35$ & \cite{landoni14} \\
GB6 J1037+5711 & 10 & 0.830 & --- & \cite{kasai22} \\
GB6 J1838+4802 & 9 & 0.300 & --- & \cite{goldoni21} \\
PMN J0816$-$1311 & 6 & 0.046 & $\geq0.288$ & \cite{pita14} \\
Ton 116 & 6 & 1.065 & $>0.483$ & \cite{paiano17} \\
Ton 396 & 6 & 0.190 & $>0.13$ & \cite{paiano17,koljonen26} \\
PKS 0735+178 & 5 & 0.424 & $\geq0.424$ & \cite{koljonen26} \\
MG1 J021114+1051 & 5 & 0.200 & --- & \cite{goldoni21} \\
1RXS J005117.7$-$624154 & 5 & 0.300 & --- & \cite{dammando24} \\
NVSS J131248$-$235046 & 5 & 0.460 & --- & \cite{arsioli25} \\
S4 1749+70 & 4 & 0.770 & $>0.3$ & \cite{paiano20} \\
\hline
\end{tabular}\hss}
\end{table*}

Optical depth depends strongly on redshift, which is difficult to measure for BL Lac objects because bright jet emission obscures the spectral lines of the host galaxy. The 4LAC-DR3 redshifts come from publications spanning many years, so we checked the values for bright and distant objects against the literature. We revised ten redshifts and excluded 13 objects without measured redshifts, for which only lower limits, host-galaxy imaging estimates, or photometric estimates were available (Table~1). The final sample contains 73 BL Lac objects (1677 photons within $0.3^\circ$), 58 of them at $z>0.1$. We did not use redshifts inferred from gamma-ray attenuation because those estimates depend on the EBL model.

The adopted redshifts of six sources remain uncertain (Table~1). Shaw et al.~\cite{shaw13} reported a redshift for 1ES~0502+675, but Goldoni et al.~\cite{goldoni21} consider it unknown because a nearby star contaminates the spectrum. For S5~0716+714, Ly$\alpha$ absorption constrains the redshift to $0.227<z<0.254$~\cite{dorigo22}. The value $z=0.2304$ is based on its association with a galaxy group, with a membership probability above 99\%~\cite{pichel23}. For KUV~00311$-$1938, the catalog value $z=0.61$ is tentative. Only the lower limit of 0.506 is secure~\cite{pita14}, although a possible galaxy group association suggests $z\approx0.63$~\cite{koljonen24}. For S4~0954+65, the lower limit $z\geq0.45$ inferred from a featureless spectrum~\cite{landoni15} conflicts with the detection of a weak Mg~II line at $z=0.3694$~\cite{becerra21}. The redshifts of GB6~J0316+0904~\cite{chang19} and RX~J0115.7+2519 are also uncertain. For the latter, the SDSS spectroscopic redshift of $z=0.376$~\cite{ahumada20} differs from the catalog value of 0.358. Section~\ref{sec:results} discusses how these uncertainties affect the result.

\subsection{Distant and nearby samples}

\begin{table*}[t]
\tabl[2]{BL Lac objects used in the spectral comparison. $N$ is the number of photons with observed energy $E>100$~GeV within $0.3^\circ$ of the source. For nearby sources, $N_1$ and $N_2$ are the numbers of photons with rest-frame energies above 143 and 160~GeV, respectively}
\vskip1.5mm
\hbox to\textwidth{\hss\footnotesize
\begin{tabular}{llcccc}
\hline
\rule{0pt}{2.5ex}Source & 4FGL & $z$ & $N$ & $N_1$ & $N_2$ \\
\hline
\multicolumn{6}{c}{\rule{0pt}{2.5ex}Distant sample, $z_0=0.6$} \\
PKS 1424+240 & J1427.0+2348 & 0.6035 & 31 & & \\
KUV 00311$-$1938 & J0033.5$-$1921 & 0.610 & 5 & & \\
\hline
\multicolumn{6}{c}{\rule{0pt}{2.5ex}Distant sample, $z_0=0.43$} \\
PG 1553+113 & J1555.7+1111 & 0.433 & 89 & & \\
1RXS J194455.3$-$214318 & J1944.9$-$2143 & 0.4263 & 7 & & \\
PMN J0622$-$2605 & J0622.3$-$2605 & 0.4145 & 7 & & \\
\hline
\multicolumn{6}{c}{\rule{0pt}{2.5ex}Nearby sample, $z<0.1$} \\
Mrk 421 & J1104.4+3812 & 0.030 & 385 & 265 & 227 \\
1ES 1959+650 & J2000.0+6508 & 0.047 & 175 & 126 & 110 \\
Mrk 501 & J1653.8+3945 & 0.033 & 124 & 79 & 66 \\
BL Lac & J2202.7+4216 & 0.069 & 44 & 27 & 21 \\
PKS 2005$-$489 & J2009.4$-$4849 & 0.071 & 26 & 16 & 13 \\
I Zw 187 & J1728.3+5013 & 0.055 & 15 & 11 & 10 \\
Mrk 180 & J1136.4+7009 & 0.045 & 15 & 8 & 6 \\
PMN J0847$-$2337 & J0847.0$-$2336 & 0.059 & 11 & 8 & 6 \\
AP Lib & J1517.7$-$2422 & 0.048 & 7 & 7 & 5 \\
TXS 2320+343 & J2322.7+3436 & 0.098 & 7 & 4 & 4 \\
MG2 J190411+3627 & J1904.1+3627 & 0.090 & 6 & 3 & 3 \\
V Zw 326 & J0312.9+3614 & 0.072 & 6 & 5 & 3 \\
PKS 0352$-$686 & J0353.0$-$6831 & 0.087 & 6 & 3 & 3 \\
S3 1741+19 & J1744.0+1935 & 0.084 & 5 & 3 & 3 \\
PMN J0039$-$2220 & J0039.1$-$2219 & 0.0615 & 4 & 3 & 3 \\
\hline
\rule{0pt}{2.5ex}Total, $z<0.1$ & & & 836 & 568 & 483 \\
\hline
\end{tabular}\hss}
\end{table*}

For the spectral comparison, we selected distant sources with reliable redshifts and sufficient photon counts (Table~2).

The first distant group comprises PKS~1424+240 (31 photons) and KUV~00311$-$1938 (5 photons). Several independent methods support the redshift of PKS~1424+240. The Ly$\beta$ and Ly$\gamma$ absorption lines give a lower limit of $z\geq0.6035$~\cite{furniss13}, emission lines give 0.604~\cite{paiano17}, and the object probably belongs to a galaxy group at $z=0.601$~\cite{rovero16}. We adopted a common value of $z_0=0.6035$ for both objects.

The second group comprises PG~1553+113 ($z=0.433$~\cite{johnson19,dorigo22}), 1RXS~J194455.3$-$214318, and PMN~J0622$-$2605 ($z=0.426$ and 0.415, respectively~\cite{rajput25}). Of the 103 photons in this group, 89 come from PG~1553+113. We adopted $z_0=0.433$ for this group.

The nearby sample ($z<0.1$) contains 15 BL Lac objects and 836 photons. Mrk~421, 1ES~1959+650, and Mrk~501 contribute 82\% of these photons.

\section{Methods}\label{sec:method}

\subsection{Optical depth}

The fraction of photons from a source at redshift $z$ that reach the observer is $e^{-\tau(E,z)}$, where $E$ is the observed energy. The optical depth $\tau$ depends on the EBL photon density along the gamma-ray path and the pair-production cross section~\cite{dwek13}. Most photons in our analysis have rest-frame energies below 600~GeV, so their attenuation is governed mainly by the optical and near-infrared EBL density~\cite{dwek13}.

We test the EBL model of Franceschini and Rodighiero~\cite{franceschini17}, based on observed galaxy luminosity functions and their evolution. We use the corrected optical-depth tables~\cite{franceschini18}, interpolating linearly in $z$ and $\ln E$.

\subsection{Comparison of nearby and distant sources}\label{sec:ks}

We converted the energy of each event to the source rest frame using $E'=E(1+z)$. The observed threshold of 100~GeV corresponds to $E'_{\min}=160$ and 143~GeV at $z_0=0.6035$ and 0.433, respectively. For each comparison, we selected photons from the nearby sample above the corresponding rest-frame threshold.

We assume that the intrinsic spectra of BL Lac objects at different redshifts have the same shape on average. We can then assign each photon in the nearby sample, with observed energy $E_i$ and source redshift $z_i$, a weight
\begin{equation}
w_i=C\exp\left[\tau(E_i,z_i)-\tau\left(\frac{E'_i}{1+z_0},z_0\right)\right],
\label{eq:w}
\end{equation}
where the normalization constant $C$ satisfies $\sum_i w_i=1$. The first term in the exponent removes the attenuation between the nearby source and the observer. The second accounts for attenuation at the redshift $z_0$ of the distant sample. Equal weights correspond to the case without attenuation.

We compared the photon energy distributions of the distant and weighted nearby samples using the two-sample Kolmogorov--Smirnov statistic $D$, the maximum difference between their cumulative distribution functions. The comparison uses only the spectral shapes and is independent of source flux and exposure. To calculate the probability $p$ of obtaining a difference at least this large by chance, we used the asymptotic Kolmogorov distribution $K$ generalized to weighted samples~\cite{trusina20},
\begin{equation}
p=1-K(T)=2\sum_{j=1}^{\infty}(-1)^{j+1}e^{-2j^2T^2},
\label{eq:p}
\end{equation}
where $T=\sqrt{NM_e/(N+M_e)}\,D$, $N$ is the number of photons in the distant sample, and $M_e=(\sum_i w_i)^2/\sum_i w_i^2$ is the effective size of the weighted nearby sample (362 and 471 for samples of 483 and 568 photons, respectively). For the case without attenuation, all weights are equal and we calculated $p$ from the exact distribution of $D$.

\subsection{Measuring attenuation with the full BL Lac sample}\label{sec:fit}

To measure the strength of attenuation using the full sample, we performed a maximum-likelihood fit. We assume that the intrinsic rest-frame spectra of BL Lac objects are the same on average and describe them with a common log-parabola,
\begin{equation}
S(E')\propto\left(\frac{E'}{E_0}\right)^{-\gamma-\beta\ln(E'/E_0)},\quad E_0=300~\text{GeV}.
\label{eq:S}
\end{equation}
We multiply the model optical depth by a free parameter $b$. The model prediction corresponds to $b=1$, and zero attenuation to $b=0$. Following the practice of the Fermi-LAT catalogs~\cite{abdollahi20}, we chose a reference energy $E_0$ near the center of the photon energy distribution, where the spectral parameters are least correlated. Its choice affects only $\gamma$. The intrinsic spectra of all sources turn over at the same rest-frame energy $E'$, whereas the onset of attenuation shifts to lower energies with increasing $z$. This difference allows us to distinguish the two effects.

The probability density for a photon from source $j$ at redshift $z_j$ to have observed energy $E$ is
\begin{equation}
P_j(E)=\frac{S\bigl(E(1+z_j)\bigr)\,e^{-b\tau(E,z_j)}}{I_j},
\label{eq:P}
\end{equation}
where the denominator
\begin{equation}
I_j=\int\limits_{100~\text{GeV}}^{5~\text{TeV}}S\bigl(E(1+z_j)\bigr)\,e^{-b\tau(E,z_j)}\,dE
\label{eq:I}
\end{equation}
normalizes $P_j(E)$ to unit integral over the energy range from 100~GeV to 5~TeV. We neglected the background, which accounts for less than 1\% of the photons. We estimated $\gamma$, $\beta$, and $b$ by maximizing the log-likelihood
\begin{equation}
\ln \mathcal{L}=\sum_j\sum_{i\in j}\ln P_j(E_i).
\label{eq:L}
\end{equation}

We determined the statistical uncertainty on $b$ and the significance of attenuation from the profile of the test statistic
\begin{equation}
\mathrm{TS}(b)=2\ln\frac{\mathcal{L}_{\max}}{\mathcal{L}(b)},
\label{eq:TS}
\end{equation}
where we maximized the likelihood over $\gamma$ and $\beta$ at each fixed $b$. Following Banerjee et al.~\cite{banerjee26}, we express the significance of attenuation as $\sqrt{\mathrm{TS}_{\rm EBL}}$, where $\mathrm{TS}_{\rm EBL}=\mathrm{TS}(b=0)$.

\section{Results}\label{sec:results}

\subsection{Comparison of nearby and distant sources}

\begin{figure*}[t]
    \centering
    \includegraphics[width=\textwidth]{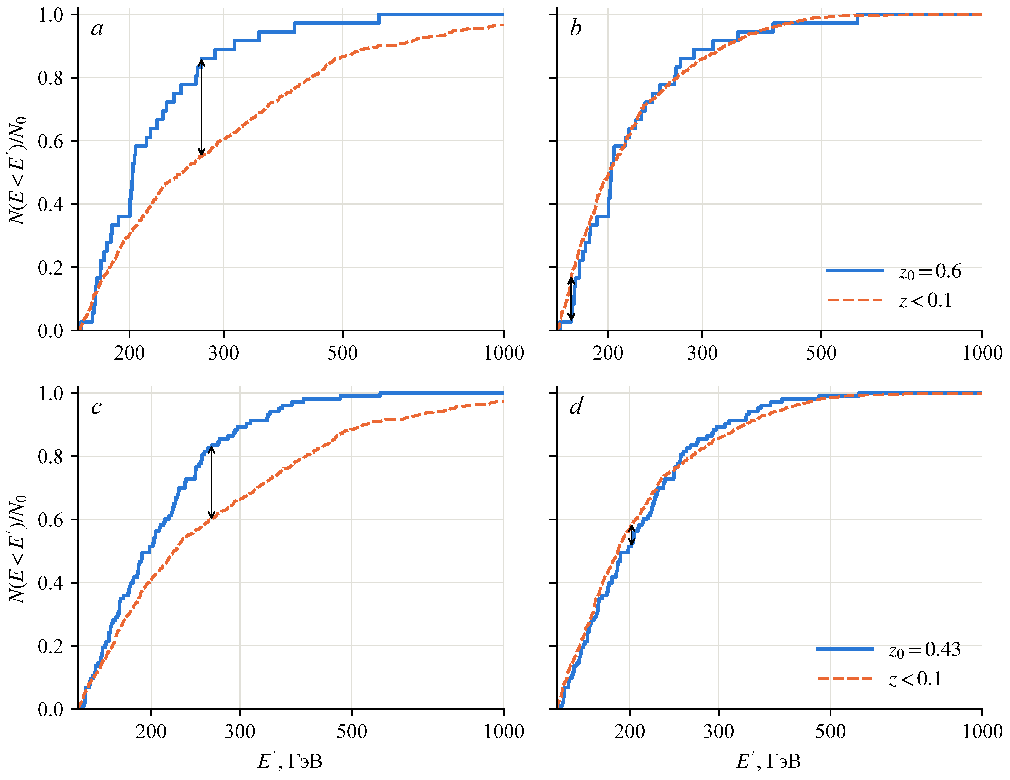}
    \caption{Cumulative distributions of rest-frame photon energies for distant (solid line) and nearby (dashed line) BL Lac objects. Panels \textit{a} and \textit{b} show the distant sample at $z_0=0.6$ (36 photons), and panels \textit{c} and \textit{d} show the sample at $z_0=0.43$ (103 photons). Panels \textit{a} and \textit{c} neglect attenuation. In panels \textit{b} and \textit{d}, the nearby sample is reweighted to account for attenuation at the redshift of the distant sample using the EBL model~\cite{franceschini17,franceschini18}. $N(E<E')$ counts photons with rest-frame energies below $E'$, and $N_0$ is the total photon count. For the nearby sample in panels \textit{b} and \textit{d}, sums of photon weights replace the counts. Arrows indicate the maximum difference $D$.}
    \label{fig:ks}
\end{figure*}

Figure~1 and Table~3 show the spectral comparisons. When attenuation is neglected, the distant BL Lac objects have appreciably softer spectra than the nearby objects. The probabilities of a difference at least this large arising by chance are $2.3\times10^{-3}$ ($3.0\sigma$) at $z_0=0.6$ and $9.0\times10^{-5}$ ($3.9\sigma$) at $z_0=0.43$. Including attenuation from the EBL model brings the distributions into agreement, with $p=0.50$ and 0.78, respectively. Excluding KUV~00311$-$1938, whose redshift is disputed, has little effect on the result, giving $p=2.4\times10^{-3}$ without attenuation and 0.35 with attenuation.

\begin{table}[t]
\tabl[3]{Kolmogorov--Smirnov comparison of distant and nearby BL Lac spectra. $N_{\tau>1}$ gives the observed number of photons with $\tau>1$ in the distant sample and the number expected from the nearby-source spectrum}
\vskip1.5mm
\footnotesize
\begin{tabular}{>{\raggedright\arraybackslash}p{27mm}cc}
\hline
\rule{0pt}{2.5ex} & $z_0=0.6$ & $z_0=0.43$ \\
\hline
\rule{0pt}{2.5ex}Photon counts, distant / nearby & 36 / 483 & 103 / 568 \\
\hline
\multicolumn{3}{c}{\rule{0pt}{2.5ex}Without attenuation} \\
$D$ & 0.310 & 0.236 \\
$p$ & $2.3\times10^{-3}$ & $9.0\times10^{-5}$ \\
\hline
\multicolumn{3}{c}{\rule{0pt}{2.5ex}With attenuation} \\
$D$ & 0.144 & 0.072 \\
$p$ & 0.50 & 0.78 \\
\hline
\rule{0pt}{2.5ex}$N_{\tau>1}$, observed & 4 & 6 \\
$N_{\tau>1}$, expected without attenuation & 14.3 & 27.2 \\
$N_{\tau>1}$, expected with attenuation & 5.1 & 9.1 \\
\hline
\end{tabular}
\end{table}

Attenuation is also evident in the photon counts at $\tau > 1$. We observe about a quarter of the number expected without attenuation, consistent with the model prediction (Table~3). The sharp step at $E'\approx200$~GeV in the distant sample at $z_0=0.6$ (Fig.~1\textit{a}) arises from eight photons from PKS~1424+240 with observed energies of 125--128~GeV, recorded in different years. The feature is narrower than the LAT energy resolution and is therefore likely a statistical fluctuation.

\subsection{Strength of attenuation}

\begin{table}[t]
\tabl[4]{Scale factor $b$ for the model optical depth in the baseline analysis and under alternative assumptions and selection criteria. $N_{\rm s}$ and $N$ give the numbers of sources and photons, respectively. Statistical uncertainties are derived from the profile likelihood}
\vskip1.5mm
\footnotesize
\begin{tabular}{>{\raggedright\arraybackslash}p{27mm}ccc}
\hline
\rule{0pt}{2.5ex}Selection & $N_{\rm s}$ & $N$ & $b$ \\
\hline
\rule{0pt}{2.5ex}Baseline ($0.3^\circ$) & 73 & 1677 & $0.87\pm0.13$ \\
\hline
\rule{0pt}{2.5ex}Front $<0.2^\circ$, back $<0.5^\circ$ & 73 & 1675 & $0.93\pm0.14$ \\
All 4LAC-DR3 redshifts & 86 & 1796 & $0.81\pm0.12$ \\
Excluding six sources with disputed $z$ & 67 & 1590 & $0.98\pm0.15$ \\
Excluding 1ES 0502+675 & 72 & 1635 & $0.95\pm0.14$ \\
All 4FHL BL Lac objects & 216 & 1997 & $0.85\pm0.11$ \\
\hline
\end{tabular}
\end{table}

The maximum-likelihood fit to all 73 BL Lac objects gives
\begin{equation}
b=0.87\pm0.13.
\label{eq:b}
\end{equation}
The common intrinsic spectrum has parameters $\gamma=2.24$ and $\beta=0.28$. The scale factor is consistent with unity. The detection significance of attenuation, measured by the departure of $b$ from zero, is $7.8\sigma$ ($\mathrm{TS}_{\rm EBL}\approx61$).

The result depends only weakly on the selection criteria (Table~4), with $b$ ranging from 0.81 to 0.98. In particular, allowing the photon selection radius to depend on conversion type has little effect. Front-converting events have better angular resolution than back-converting events~\cite{atwood09}. Adopting radii of $0.2^\circ$ for front events and $0.5^\circ$ for back events gives $b=0.93\pm0.14$. Using all BL Lac objects with known redshifts detected in the 4FHL catalog~\cite{acero26} gives a consistent value of $b=0.85\pm0.11$. Among the sources with disputed redshifts, 1ES~0502+675 has the largest effect. Excluding it shifts $b$ to 0.95.

The sample contains 45 photons with $\tau>1$, compared with 39.8 expected for $b=1$. At $\tau>2$ and $\tau>3$, we observe 7 and 2 photons, compared with 5.6 and 1.0 expected, respectively. We find no significant excess of photons in the regime of strong attenuation.

\section{Discussion}\label{sec:discussion}

Our value of $b$ agrees with those from other studies. For the same EBL model, an analysis of 15 years of Fermi-LAT data found $b=0.91\pm0.11$ with $\mathrm{TS}_{\rm EBL}\approx540$~\cite{banerjee26}. Our uncertainty is comparable despite a sample containing 20 times fewer sources. For an earlier model~\cite{franceschini08} that agrees with this one in the optical band, previous studies obtained $1.02\pm0.23$~\cite{ackermann12} and $0.85\pm0.10$~\cite{sanchez13}.

Our method avoids extrapolating spectra from low energies. This eliminates systematic errors associated with possible intrinsic spectral curvature between 10 and 100~GeV. The agreement among results obtained by different methods suggests that their systematic uncertainties are unlikely to exceed the precision achieved here.

The main limitation of our approach is the assumption that the intrinsic spectral shape of BL Lac objects does not evolve with redshift. This assumption is supported by a study of spectra above 50~GeV that found no variation of intrinsic spectral indices with redshift~\cite{dominguez15}.

Redshift accuracy matters for this measurement. We had to revise or discard 23 catalog values. Even with the original 4LAC-DR3 values, however, we obtain $b=0.81$, so the detection of attenuation is robust to this selection.

Further gains in precision will require more high-energy photons from distant sources and better measurements of their distances. Observations with the Cherenkov Telescope Array Observatory (CTAO), now under construction, are expected to measure EBL attenuation with a statistical uncertainty below 15\% over a wide redshift range~\cite{cta21}. The recent detection of the quasar OP~313 by the first CTAO Large-Sized Telescope illustrates the capabilities of low-threshold instruments. These observations have already yielded a constraint on the EBL density~\cite{abe26}.

\section{Conclusions}

We used 18 years of Fermi-LAT data to test the extragalactic background light model of Franceschini and Rodighiero. In the source rest frame, distant BL Lac objects ($z_0=0.6$ and $z_0=0.43$) have appreciably softer spectra than nearby objects. The spectra become consistent once the attenuation predicted by the model is included.

From 1677 photons from 73 BL Lac objects, we measure an optical-depth scale factor of $b=0.87\pm0.13$. This result confirms gamma-ray attenuation by the EBL and agrees with the model. We find no evidence for anomalous transparency of the Universe over the range studied.

Our method requires no spectral extrapolation from low energies and complements analyses of individual blazar spectra.

\section*{Acknowledgments}
The authors thank S.~V.~Troitsky for helpful discussions of the problem and valuable comments.
\section*{Funding}

This work was supported by the Russian Science Foundation under grant No.~25-12-00111.

\section*{Conflict of Interest}

The authors declare that they have no conflicts of interest.


\end{document}